%% file: paper.tex
\documentclass[acmsmall]{acmart}
\input{src/preamble}

\setcopyright{cc}
\setcctype{by}
\acmDOI{10.1145/3808332}
\acmYear{2026}
\acmJournal{PACMPL}
\acmVolume{10}
\acmNumber{PLDI}
\acmArticle{254}
\acmMonth{6}
\acmSubmissionID{pldi26main-p660-p}
\received{2025-11-14}
\received[accepted]{2026-04-03}

\begin{document}

\title{\tool: Extracting Formal Specifications from Natural Language Description for Trustworthy Oracles}

\author{Dongjae Lee}
\orcid{0009-0001-0073-5184}
\affiliation{%
  \institution{KAIST}
  \city{Daejeon}
  \country{Republic of Korea}
}
\email{dongjae.lee00@kaist.ac.kr}

\author{Kihong Heo}
\orcid{0000-0003-2671-0142}
\affiliation{%
  \institution{KAIST}
  \city{Daejeon}
  \country{Republic of Korea}
}
\email{kihong.heo@kaist.ac.kr}

\ccsdesc[500]{Theory of computation~Program specifications}
\ccsdesc[300]{Software and its engineering~Formal software verification}
\ccsdesc[100]{Computing methodologies~Natural language processing}

\keywords{Specification, Code Generation, Program Verification, Large Language Model}
\input{src/abstract}

\settopmatter{printacmref=false}
\setcopyright{none}
\renewcommand\footnotetextcopyrightpermission[1]{}
\pagestyle{plain}

\maketitle

\input{src/intro}
\input{src/overview}
\input{src/design}
\input{src/evaluation}
\input{src/related}
\input{src/conclusion}

\input{src/data-availability.tex}
\input{src/ack.tex}

\bibliographystyle{ACM-Reference-Format}
\bibliography{references}


\end{document}

%% file: src/preamble.tex
\usepackage{amsmath,amsfonts}
\usepackage[ruled,linesnumbered,vlined]{algorithm2e}
\usepackage{algorithmicx, algpseudocode}
\usepackage{booktabs}
\usepackage[inline]{enumitem}
\usepackage[inline,nomargin,index]{fixme}
\usepackage[labelformat=simple]{subcaption}
\usepackage{listings}
\usepackage{lstlinebgrd}
\usepackage{url}
\usepackage{balance}
\usepackage{subcaption}
\usepackage[dvipsnames]{xcolor}
\usepackage{simplebnf}
\usepackage{array, multirow}
\usepackage{mathpartir}
\usepackage{multicol}
\usepackage{siunitx}

\usepackage{soul}
\colorlet{bgblue}{SkyBlue!55}
\colorlet{bgred}{red!30}
\colorlet{bggreen}{green!30}
\colorlet{bgyellow}{Goldenrod}
\newcommand{\hlgreen}[1]{\sethlcolor{bggreen}\hl{#1}}
\newcommand{\hlblue}[1]{\sethlcolor{bgblue}\hl{#1}}
\newcommand{\hlyellow}[1]{\sethlcolor{bgyellow}\hl{#1}}
\newcommand{\hlred}[1]{\sethlcolor{bgred}\hl{#1}}

\newcolumntype{C}{>{\centering\arraybackslash}m{20mm}}

\usepackage{enumitem}

\fxsetup{theme=color,mode=multiuser}
\FXRegisterAuthor{kh}{akh}{\color{red}KH}
\FXRegisterAuthor{dj}{adj}{\color{blue}DJ}

\newcommand{\tool}{\textsc{Expecto}}
\newcommand{\toolvanilla}{\textsc{Expecto}$^-$}
\newcommand{\nltopostcond}{\textsc{NL2Postcond}}
\newcommand{\clover}{\textsc{Clover}}
\newcommand{\specgen}{\textsc{SpecGen}}
\newcommand{\nltopostcondbase}{\textsc{Base}}
\newcommand{\nltopostcondsimple}{\textsc{Simple}}

\newcommand{\mono}{\textsc{Mono}}
\newcommand{\topdown}{\textsc{TopDown}}
\newcommand{\treesearch}{\textsc{TreeSearch}}
\newcommand{\lctc}{\textsc{LC+TC}}
\newcommand{\lc}{\textsc{LC}}
\newcommand{\vanilla}{\textsc{Vanilla}}

\newcommand{\refinement}{\textsf{SpecRefinement}}
\newcommand{\validation}{\textsf{SpecValidation}}
\newcommand{\repair}{\textsf{SpecRepair}}

\newcommand{\humaneval}{\textsf{HumanEval}}
\newcommand{\mbpp}{\textsf{MBPP}}
\newcommand{\humanevalplus}{\textsf{HumanEval+}}

\newcommand{\apps}{\textsf{APPS}}
\newcommand{\defects}{\textsf{Defects4J}}

\newcommand{\spec}{\phi}
\newcommand{\infspec}{\spec_{nl}}
\newcommand{\fspec}{\spec_{f}}
\newcommand{\infdef}{D_{nl}}
\newcommand{\fdef}{D_{f}}

\newcommand{\sound}[1]{\mathit{Sound}_{\text{#1}}}
\newcommand{\complete}[1]{\mathit{Complete}_{\text{#1}}}

\newcommand{\lang}{\mathcal{L}}
\newcommand{\progset}[1]{\mathit{P}(#1)}

\newcommand{\pq}{\mathcal{Q}}

\newcommand{\refined}{\mathcal{R}}
\newcommand{\tuple}[2]{\langle #1, #2 \rangle}

\newcommand{\isvalid}{\mathit{isValid}}
\newcommand{\feedback}{\mathit{feedback}}

\newcommand{\cpbenchimp}{1.20--2.81$\times$} 
\newcommand{\heplusimpbase}{19.7\%} 
\newcommand{\heplusimpsimple}{24.1\%} 
\newcommand{\appsimpbase}{145.8\%} 
\newcommand{\appsimpsimple}{181.0\%} 
\newcommand{\heplusimpvanilla}{39.2\%} 
\newcommand{\appsimpvanilla}{110.7\%} 
\newcommand{\numofcandidates}{3} 
\newcommand{\lines}{18K} 
\newcommand{\defectsbugs}{336} 
\newcommand{\defectsmethods}{501} 
\newcommand{\newdefectsimp}{3.0--7.0$\times$} 

\newcommand{\reSpec}{\texttt{Spec}}
\newcommand{\reValidPos}{\texttt{ValidPos}}
\newcommand{\reWipesAll}{\texttt{WipesAll}}
\newcommand{\reIsWall}{\texttt{IsWall}}

\lstdefinelanguage{DSL}{
  morekeywords={[1]def, var},
  morekeywords={[2]int, string, bool, list, tuple, if, then, else, record, option},
  morekeywords={[3]ensure, require},
  morestring=[b]',
  morecomment=[l]{\#},
  literate=
    {∧}{{$\wedge$ }}1
    {∀}{{$\forall$}}1
    {∨}{{$\vee$ }}1
    {¬}{{$\neg$}}1
    {∃}{{$\exists$}}1
    {∀}{{$\forall$}}1
    {(omitted)}{{{\color{blue}\textit{(omitted)}}}}1
}
\definecolor{aqua}{rgb}{0, 1, 1}
\definecolor{darkgreen}{rgb}{0, 0.5, 0}
\definecolor{darkred}{rgb}{0.5, 0, 0}

\makeatletter
\def\arcr{\@arraycr}
\makeatother

\newcommand{\Spec}{\mathcal{S}}
\newcommand{\Def}{\mathcal{D}}

\newcommand{\TransSpec}{\mathcal{T}_\Spec}
\newcommand{\TransDef}{\mathcal{T}_\Def}

\newcommand{\Cons}{\mathcal{C}}

\newcommand{\true}{\textsf{true}}

\newcommand{\kwdef}{\texttt{def}}

\newcommand{\tabC}{\textbf{C}}
\newcommand{\tabS}{\textbf{S}}
\newcommand{\tabW}{\textbf{W}}
\newcommand{\tabSC}{\textbf{S\&C}}

%% file: src/abstract.tex
\begin{abstract}
  Specification-Driven Development (SDD) has emerged as a promising paradigm in software development.
  This trend is fueled by recent advances in leveraging large language models (LLMs) to generate code from user intents
  expressed in natural language.
  However, the reliance on natural language specifications introduces ambiguity and challenges in ensuring correctness.
  To address these problems, we present \tool{}, a system that automatically extracts trustworthy formal specifications
  from natural language intents.
  \tool{} employs a neuro-symbolic approach, combining the strengths of LLMs and program synthesis techniques.
  Our key idea is to adopt a top-down, modular specification synthesis algorithm that breaks down the complex task of
  specification extraction into manageable units.
  The specifications are written in a domain-specific language (DSL) designed to succinctly express formal specifications of functional requirements.
  This modular synthesis with a concise DSL reduces the reasoning complexity for LLMs and enhances the accuracy of the
  extracted specifications.
  Our results demonstrate that \tool{} significantly improves the accuracy and reliability of extracted specifications
  compared to a monolithic, purely LLM-based approach.
  Furthermore, when applied to real-world buggy programs in \defects{},
  \tool{} successfully generates formal specifications that detect more bugs than the baselines.
\end{abstract}

%% file: src/intro.tex
\section{Introduction}%
\label{sec:intro}

Recent advances in large language models (LLMs) have been changing the landscape of software development.
Instead of writing code manually, developers can now describe their intent in natural language and
let LLM-based coding assistants generate code automatically.
In this new paradigm, the importance of specifying requirements and ensuring the correctness of generated code
has increased significantly.
This shift has led to a growing interest in Specification-Driven Development (SDD).
In SDD, developers are encouraged to write specifications in a systematic way, so that
the coding assistants generate code that satisfies the specification.
Representative examples include SpecKit~\cite{Den2025} from GitHub and KIRO~\cite{Kiro2025} from AWS.

However, current state-of-the-art systems still rely solely on specifications written in natural language.
SDD systems take natural language specifications as input in a format such as markdown
and merely use them as part of the prompts for code generation models.
Such natural language specifications are often ambiguous and not machine-checkable.
This limitation continues to impose a substantial burden on developers to verify that the generated code
faithfully reflects their intent.
In fact, a recent developer survey by Stack Overflow reveals that
a large portion of developers experience difficulties when using AI coding assistants~\cite{StackOverflow2025}.

To tackle these challenges, we propose \tool{}, a system that automatically extracts formal specifications from user intents
expressed in natural language.
The extracted formal specifications are written in our domain-specific language (DSL).
Our DSL is an extension of the specification language used in Dafny~\cite{Leino2010}.
The DSL can concisely and unambiguously express a wide range of functional requirements.
This allows users to easily check that their intents are accurately reflected in the formal specifications.
Moreover, the correctness of model-generated code can be automatically validated in combination with conventional verification
and testing techniques.

A straightforward approach is to directly prompt LLMs to generate formal specifications.
However, such monolithic and purely LLM-based specification generation faces two main problems.
First, generating a complete formal specification in one shot often overwhelms LLMs.
This complexity often exceeds the models' reasoning capabilities, leading to mistakes and omissions in the specifications.
Second, validating the correctness of a generated specification only after the entire process can be inefficient.
Even a small error in the middle of the specification can render the entire specification useless or require significant effort to repair.
It is highly inefficient to discover and fix such small errors after the entire specification is generated.

\tool{} leverages a neuro-symbolic approach that combines the strengths of LLMs and program synthesis techniques.
We introduce a top-down and modular algorithm that synthesizes specifications hierarchically,
from high-level structures to low-level details.
Instead of generating the entire specification monolithically,
\tool{} first formalizes a high-level outline of the specification using an LLM,
and then recursively formalizes each subcomponent (i.e., functions or predicates) in a top-down manner.
This approach treats the generation of a formal definition for each predicate or function as an independent unit of work.
Such modularity significantly reduces the reasoning complexity required for LLMs, enabling them to produce more accurate specifications.

Moreover, this modular design allows the continuous validation of partially extracted specifications during the synthesis process.
At each step in the specification synthesis, \tool{} checks the well-formedness and type correctness
of newly generated components.
Furthermore, \tool{} checks consistency with user-provided input-output examples (if any) using an SMT solver.
Functions that have not yet been formalized are treated as uninterpreted functions.
This allows continuous validation even with incomplete specifications
and helps prune incorrect partial specifications early in the synthesis process.


We implemented \tool{}, which extracts formal specifications from natural language descriptions of programming problems.
We evaluated the effectiveness of \tool{} on
competitive programming benchmarks (\humanevalplus{}~\cite{Chen2021c,Liu2023c} and \apps{}~\cite{Hendrycks2021})
and real-world bug benchmarks (\defects{}~\cite{Just2014}).
The results show that \tool{} significantly outperforms the baseline approaches
that directly generate formal specifications using LLMs in a monolithic manner.
\tool{} generated \cpbenchimp{} more correct specifications than the baselines
for competitive programming problems.
Additionally, when applied to real-world buggy Java programs in \defects{},
\tool{} successfully extracted \newdefectsimp{} more correct formal specifications that can detect bugs compared to the baseline.

We summarize our contributions below:
\begin{itemize}[leftmargin=*]
  \item We present \tool{}, a system that automatically extracts formal specifications from natural language descriptions.
  \item We design a neuro-symbolic specification synthesis algorithm based on a top-down and modular approach.
        The algorithm employs a continuous specification validation method to mitigate hallucinations of LLMs
        and improve the efficiency of specification extraction.
  \item We demonstrate the effectiveness of our approach on competitive programming benchmarks and real-world bug benchmarks.
        \tool{} outperforms baseline approaches by a significant margin in generating correct formal specifications.
  \item Our tool and datasets are publicly available at GitHub (\url{https://github.com/prosyslab/expecto-artifact}) and
        Zenodo (\url{https://doi.org/10.5281/zenodo.19450217}).
\end{itemize}

%% file: src/overview.tex
\section{Overview}%
\label{sec:overview}


\subsection{Motivating Example}
\label{sec:motivating-example}

\begin{figure*}[t]
  \centering
  \begin{subfigure}[b]{\textwidth}
    \setlength{\fboxsep}{1pt}
    \centering
    \fbox{
      \begin{minipage}{0.95\textwidth}
        \sf\small
        \hlgreen{Depot is a rectangular checkered field of n $\times$ m size.}
        Each cell in a field can be empty (".") or it can be \hlred{occupied by a wall ("*")}. You have one bomb.
        \hlyellow{If you lay the bomb at the cell (x, y), then after triggering it will wipe out all walls in the row
          x and all walls in the column y.}
        \hlblue{You are to determine if it is possible to wipe out all walls in the depot by placing and triggering exactly one bomb.}
        \hlgreen{The bomb can be laid both in an empty cell or in a cell occupied by a wall.}\\
        \textbf{Example}\\
        Input: (1,1,[["*"]])\\
        Output: (True, 1, 1)
      \end{minipage}
    }
    \caption{}%
    \label{fig:overview-io-a}
  \end{subfigure}%
  \hfill
  \vspace{-0.05in}
  \begin{subfigure}[b]{\textwidth}
    \centering
    \input{figure/overview.io.spec.tex}
    \vspace{-0.15in}
    \caption{}%
    \label{fig:overview-io-b}
  \end{subfigure}
  \vspace{-0.2in}
  \caption{A problem statement in natural language \subref{fig:overview-io-a} and its formal specification extracted by \tool{} \subref{fig:overview-io-b}}
  \label{fig:overview-io}
\end{figure*}

In this section, we illustrate the main idea of \tool{} using a running example from a competitive programming problem in the \apps{} benchmark.
\autoref{fig:overview-io-a} shows the problem statement written in natural language.
Like other programming tasks for AI models, the problem statement describes the desired functionality of a program
as well as a few input-output examples.
At a high level, the functional specification (\hlblue{\textit{Spec}}) is defined as a combination of two sub-constraints:
\begin{enumerate*}
  \item the validity of the cell to place a bomb (\hlgreen{\textit{ValidPos}}), and
  \item the effect of placing a bomb on the walls (\hlyellow{\textit{WipesAll}}).
\end{enumerate*}
The effect of placing a bomb is further defined based on the presence of walls (\hlred{\textit{IsWall}}).
Each color highlights the corresponding part of the problem statement that describes each constraint.

Such problem statements often contain multiple hierarchical constraints with tricky logical relationships among them.
For instance, according to the provided input-output example,
the problem assumes the 1-based indexing for the depot cells like matrix notation in mathematics (\textit{ValidPos}).
However, the actual implementation and machine-checkable specifications typically use
0-based indexing, like array notation in programming languages (\textit{WipesAll} and \textit{IsWall}).

Existing work often fails to correctly formalize such complex specifications.
State-of-the-art techniques, such as \nltopostcond{}~\cite{Endres2024}, attempt to generate the entire formal specification in one shot.
Such \emph{monolithic} approaches typically incur
significant reasoning burden on LLMs, leading to incorrect or incomplete specifications.

For example, \autoref{fig:overview-nl2postcond-base-output} shows a formal specification generated by \nltopostcond{}~\cite{Endres2024}
in the form of an assertion statement in Python.
Their approach merely relies on prompt engineering to guide the model to generate the entire specification.
The first assertion of \autoref{fig:overview-nl2postcond-base-output} is generated by their \nltopostcondbase{} prompting strategy.
While effective for simple tasks, this monolithic approach struggles with complex specifications that involve multiple hierarchical constraints.
The red-colored parts in the specification indicate errors where the generated specification does not align with the intended functionality.
The first error should be replaced with the condition in the green-colored part,
and the second error should be removed entirely.
To handle the complexity, \nltopostcond{} introduces another prompting strategy called \nltopostcondsimple{}, which is shown in
the second assertion of \autoref{fig:overview-nl2postcond-base-output}.
However, this strategy produces a too weak specification that fails to capture the intended functionality.

\begin{figure*}[t]
  \centering
  \begin{subfigure}[b]{0.476\textwidth}
    \centering
    \setlength{\fboxsep}{1pt}
\begin{lstlisting}[language=Python]
# Base prompt
assert possible == any(
    |||\hspace{-1em}\colorbox{red!30}{all((cell[i][x - 1] == "*" or cell[y - 1][j] == "*")}|
    |||\hspace{-1em}\colorbox{green!30}{all((x == j + 1 or y == i + 1)}|
    if cell[i][j] == "*" else True
        for i in range(n)
        for j in range(m))
    for y in range(1, n + 1)
    for x in range(1, m + 1)
) and (
    not possible or
    all((cell[i][x - 1] == "*" or cell[y - 1][j] == "*")
        if cell[i][j] == "*" else True
        for i in range(n)
        for j in range(m))
        |||\hspace{-1em}\colorbox{red!30}{for y, x in [(y, x)]}|
)

# Simple prompt
assert (not possible)
    or (1 <= y <= n and 1 <= x <= m)
\end{lstlisting}
    \caption{}%
    \label{fig:overview-nl2postcond-base-output}
  \end{subfigure}
  \hfill
  \begin{subfigure}[b]{0.48\textwidth}
    \centering
\begin{lstlisting}[language=DSL]
def Spec(n: int, m: int, cell: list[string],
                     possible: bool, x: int, y: int) {
    if possible then
        ValidPos(x, y, n, m) ∧ WipesAll(x, y, n, m, cell)
    else
        ∀(r: int, c: int) ::
            (ValidPos(r, c, n, m) ==>
              ¬WipesAll(r, c, n, m, cell))
}

def ValidPos(r: int, c: int, n: int, m: int) {
    (1 <= r <= n) ∧ (1 <= c <= m)
}

def WipesAll(r: int, c: int, n: int, m: int,
                             cell: list[string]) {
    ∀(wr: int, wc: int) ::
        (IsWall(wr, wc, n, m, cell) ==>
            (wr + 1 == r ∨ wc + 1 == c))
}

def IsWall(r: int, c: int, n: int, m: int,
                         cell: list[string]) {
        (0 <= r < n) ∧ (0 <= c < m) ∧ (cell[r][c] == '*')
}
\end{lstlisting}
    \caption{}%
    \label{fig:overview-expecto-output}
  \end{subfigure}
  \caption{Formal specifications generated by \nltopostcond{} \subref{fig:overview-nl2postcond-base-output} and \tool{} \subref{fig:overview-expecto-output}}%
  \label{fig:overview-compare-baseline}
\end{figure*}

On the other hand, \tool{} generates a correct formal specification shown in \autoref{fig:overview-expecto-output}.
The specification is written in our domain-specific language (DSL).
The DSL is an extension of the specification language used in Dafny~\cite{Leino2010}.
This allows \tool{} to express complex functional requirements concisely and unambiguously.

\tool{} generates specifications in a \emph{top-down and modular} manner.
Predicate \texttt{Spec} at the top level captures the overall functionality by composing two sub-constraints,
\texttt{ValidPos} and \texttt{WipesAll}.
Each of the sub-constraints is defined independently.
This allows LLMs to focus on one small piece of the specification at a time, significantly reducing the reasoning complexity.
The generated specification itself is modular, making it easy for humans to compare the generated specification with the original user intent.

Moreover, \tool{} continuously validates each extracted component during the extraction process.
For example, when formalizing each predicate, \tool{} checks the well-formedness, type correctness, and consistency with the provided input-output examples.
This continuous validation enables early detection of errors and provides feedback to refine the specification iteratively.
We will provide the details of our approach in the following sections.

\subsection{Our Approach}
\label{sec:our-approach}

\begin{figure*}[t]
  \centering
  \includegraphics[width=\textwidth]{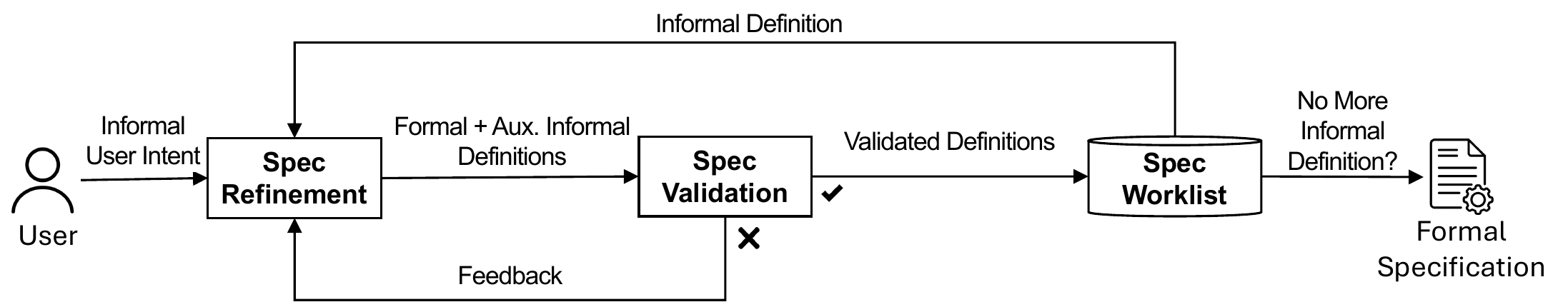}
  \caption{Overview of \tool{}}%
  \label{fig:overview-system-diagram}
\end{figure*}

\autoref{fig:overview-system-diagram} presents an overview of \tool{}.
Given a functional requirement expressed in natural language along with input-output examples (if any),
\tool{} synthesizes a formal specification in our DSL.\@
\tool{} is based on a neuro-symbolic approach that combines the strengths of large language models (LLMs) and symbolic reasoning.
At a high level, \tool{} employs a
top-down modular specification synthesis algorithm that iteratively refines and validates the specification.
The algorithm consists of two main processes: \refinement{} and \validation{}.

\refinement{} takes a natural language description and generates the formal definition of the corresponding function or predicate.
If the formalization requires auxiliary functions, this process also generates
natural language descriptions for these functions instead of formalizing them immediately.

\validation{} validates whether the extracted specifications are correct.
We check the well-formedness, type correctness, and consistency with the provided input-output examples.
Because of the modular nature of our approach, \validation{} can validate each component
even when the entire specification is not yet fully formalized.
When errors are detected in the formalization during \validation{}, \validation{} constructs feedback to \refinement{} to correct the error.
The validated definitions and the yet-to-be formalized descriptions are accumulated in a worklist.

The algorithm iteratively selects a candidate informal definition from the worklist and
performs the whole process again.
This process terminates when all functions or predicates are formally defined through iterative execution of these two procedures.
In the rest of this section, we detail each of these two processes.

\subsubsection{\refinement{}}
\label{sec:overview-refinement}
The \refinement{} process maintains and updates two sets of definitions:
\begin{enumerate*}
  \item a set $\fdef{}$ of formally defined predicates and functions, and
  \item a set $\infdef{}$ of informally described predicates and functions in natural language, yet to be formalized.
\end{enumerate*}
Initially, $\fdef{}$ is empty, and $\infdef{}$ contains only the top-level user intent in natural language.
For example, the initial set $\infdef{}$ for the example in \autoref{fig:overview-io} is as follows:
\begin{center}
  \small
  \begin{tabular}{ll}
    \toprule
    \textbf{Type}                                                                      & \textbf{Description}                       \\
    \midrule
    \lstinline[language=DSL,basicstyle=\small\ttfamily]|def Spec(n: int, m: int, ...)| & \textit{``Depot is a rectangular \ldots''} \\
    \bottomrule
  \end{tabular}
  \vspace{0.05in}
\end{center}
The type of the top-level specification \reSpec{} is inferred from input-output examples provided in the user intent.
When no examples are given, \tool{} infers the type by prompting an LLM with the user intent.

\begin{figure}[t]
  \fbox{
    \begin{minipage}{0.97\textwidth}
      \small
      \textsf{You are an expert in formal methods and program specification.
        Your goal is to generate its formal definition using the provided DSL.
          {\it [DSL description]}
        Here is the target informal definition:
        {\it [target informal definition]}
        Here are the currently defined definitions:
        {\it [current $\fdef{}$ and $\infdef{}$]}
        Avoid introducing single complex definition.
        Instead, introduce new auxiliary definitions that are simpler and more composable.}
    \end{minipage}}
  \vspace{-0.1in}
  \caption{Prompt used in the \refinement{} process}
  \label{fig:overview-refinement-prompt}
\end{figure}

The key feature of our approach is to synthesize specifications in a \emph{top-down and modular} manner.
For each iteration, \refinement{} selects a target from $\infdef{}$ and generates its formal definition using an LLM.\@
If the formalization requires auxiliary predicates or functions, \tool{} does not attempt to formalize them immediately.
Instead, we query the LLM to describe these auxiliary components in natural language and add them to $\infdef{}$ for future refinement.
\autoref{fig:overview-refinement-prompt} illustrates the prompt used in this process.
The prompt is carefully designed to encourage the LLM to decompose complex specifications into simpler, more manageable components.
In the example task, this step generates the formal definition of \reSpec{} as shown in \autoref{fig:overview-expecto-output},
along with two auxiliary predicates, \reValidPos{} and \reWipesAll{}, described in natural language:
\begin{center}
  \small
  \begin{tabular}{ll}
    \toprule
    \textbf{Type}                                                                          & \textbf{Description}                             \\
    \midrule
    \lstinline[language=DSL,basicstyle=\small\ttfamily]|def ValidPos(r: int, c: int, ...)| & \textit{``Checks if the cell \ldots''}           \\
    \lstinline[language=DSL,basicstyle=\small\ttfamily]|def WipesAll(r: int, c: int, ...)| & \textit{``Determines if placing a bomb \ldots''} \\
    \bottomrule
  \end{tabular}
  \vspace{0.05in}
\end{center}
\tool{} then validates the correctness of the generated definitions, which will be detailed in the next section.
Once validated, \tool{} adds the formally defined \reSpec{} to $\fdef{}$ and the two auxiliary predicates to $\infdef{}$
(i.e., $\fdef{} = \{ \reSpec{} \}$ and $\infdef{} = \{ \reValidPos{}, \reWipesAll{} \}$).

In the next iteration, \tool{} selects one of the auxiliary predicates from $\infdef{}$, say \reWipesAll{},
and repeats the \refinement{} process.
\tool{} generates the formal definition of \reWipesAll{} in a similar manner as shown in \autoref{fig:overview-expecto-output}.
This time, \reWipesAll{} requires another auxiliary predicate \reIsWall{}, which is again described in natural language and added to $\infdef{}$.

\tool{} repeats this process until all functions and predicates are formally defined, or
a predefined maximum number of refinement attempts is reached.
For each \refinement{}, the current $\fdef{}$ and $\infdef{}$ are provided to the LLM
to encourage the model to utilize previously defined components.
Additionally, the initial user intent is provided throughout the processes so that the LLM can continuously consider the final goal.

\subsubsection{\validation{}}
\label{sec:overview-validation}

Throughout the extraction process, \validation{} continuously validates the evolving specification against three properties: well-formedness, type correctness, and consistency with provided input-output examples (if any).
A key advantage of our modular refinement approach is that validation can proceed even when the specification
is only partially formalized.
\tool{} enables this by encoding informal definitions into uninterpreted functions, allowing early detection and
correction of incorrect formalizations.

Consider the motivating example in \autoref{fig:overview-io}.
Suppose \reSpec{} is correctly defined as shown in \autoref{fig:overview-expecto-output}
and \reValidPos{} is incorrectly formalized as follows:
\begin{lstlisting}[language=DSL, basicstyle=\small\ttfamily, xleftmargin=.06\textwidth]
def ValidPos(n: int, m: int, x: int, y: int) { (0 <= x < n) ∧ (0 <= y < m) }
\end{lstlisting}
Note that this definition assumes that the depot uses 0-based indexing.
Thus, a cell at position \texttt{(x,y)} is valid if \texttt{x} and \texttt{y} are in the range of $[0, \mathtt{n})$
and $[0, \mathtt{m})$ respectively.
However, according to the input-output example, the user intent actually requires 1-based indexing;
if a depot has size \texttt{(1, 1)}, placing a bomb at cell \texttt{(1, 1)} is valid.

Now, \tool{} validates the formal definition of \reValidPos{} with respect to the provided input-output example.
In particular, \tool{} assigns the input-output examples to the arguments of the top-level predicate \reSpec{}:
\lstinline[language=DSL, basicstyle=\ttfamily]|Spec(1, 1, [['*']], True, 1, 1)|.
Note that we cannot directly compute the truth value of \reSpec{}
even with the input-output example,
because \reWipesAll{} is not yet formally defined.
Thus, we treat the informally defined predicate \reWipesAll{} as an uninterpreted function
and formulate the validation problem as a satisfiability query.
For example, we encode the ground instance of \reSpec{} for the example into the following formula:
\begin{multline*}\small
  (\true \to (0 \le 1 < 1) \land (0 \le 1 < 1) \land \reWipesAll{}(1, 1, 1, 1, [[\texttt{`*'}]])) \land \\
  \small  (\neg \true \to \forall r,c. (0 \le r < 1) \land (0 \le c < 1) \to \neg \reWipesAll{}(r, c, 1, 1, [[\texttt{`*'}]]))
\end{multline*}
We check the satisfiability of this formula using an SMT solver.
Because of the incorrect formalization of \reValidPos{}, the SMT query cannot be satisfied.
Thus, \tool{} invalidates the current formal definition of \reValidPos{} without needing to wait for the entire specification to be formalized.

When an incorrect formalization is detected, \tool{} invokes the \refinement{} process again to correct the error.
This time, the prompt provided to the LLM includes the error message indicating the inconsistency with the input-output example.
When syntax errors or type errors are detected, the error location and error message are conveyed.
This correction process repeats until validation succeeds or the maximum number of refinement attempts is reached.

If validation succeeds, \tool{} adds the generated formal and informal definitions to a worklist for further processing.
In the next iteration, \tool{} selects another informal definition from the worklist and repeats
the \refinement{} and \validation{} processes.

\subsubsection{Top-down Specification Synthesis with Tree Search}
\label{sec:overview-tree-search}

We further incorporate a tree search strategy into our top-down modular specification synthesis.
Instead of generating a single candidate formal specification at each refinement step,
\tool{} explores multiple candidate specifications in a tree structure.
Due to the probabilistic nature of LLMs, generating multiple candidates increases the robustness of
our approach against potential errors in individual generations.
This strategy allows \tool{} to systematically employ \emph{test-time scaling}~\cite{Yao2023}
for specification synthesis.
This section describes how we extend our basic system to support the tree search strategy.

Consider the example in \autoref{fig:overview-io} again.
With tree search, \tool{} generates multiple candidate formal definitions each of which may introduce different auxiliary predicates.
Suppose \tool{} generates the following two candidate formal definitions for \reSpec{} at the first refinement step:
\begin{center}
  \vspace{0.05in}
  \small
  \begin{tabular}{cc}
    \toprule
    \textbf{Formal Definition} & \textbf{Informal Auxiliary Definitions}  \\
    \midrule
    $\reSpec_1$                & $\{ \reValidPos_{1}, \reWipesAll_{1} \}$ \\
    $\reSpec_2$                & $\{ \reValidPos_{2}, \reWipesAll_{2} \}$ \\
    \bottomrule
  \end{tabular}
  \vspace{0.05in}
\end{center}
where $\reValidPos{}_{i}$ and $\reWipesAll{}_i$ are auxiliary predicates or functions described in natural language
that are used in the corresponding formal definition $\mathtt{Spec}_i$.
Then we validate each candidate pair of formal definition and auxiliary definitions in \validation{} as described in \autoref{sec:overview-validation}.
Finally, we store each validated candidate $\langle \{ \reSpec_i\}, \{ \reValidPos_{i}, \reWipesAll_{i} \} \rangle$,
into the worklist.
Notice that each set in a pair represents a set of formal and informal definitions, respectively,
which explores the same path in the tree search.

\tool{} guides the tree search using a greedy strategy.
We prioritize candidates that have fewer informal definitions and more formal definitions in the worklist.
For example, if the worklist contains the following two candidates:
\[
  \big\{\langle \{ \reSpec_1, \reValidPos_{1} \}, \{ \reWipesAll_{1}  \}\rangle,~~
  \langle \{ \reSpec{}_2\}, \{ \reValidPos_{2}, \reWipesAll_2 \}\rangle  \big\}
\]
The first candidate has two formal definitions and one informal definition,
while the second candidate has one formal definition and two informal definitions.
In the next iteration, \tool{} selects the first candidate for further refinement since it has fewer informal definitions
to be formalized.
Note that each refinement may generate different sets of auxiliary definitions.
Thus, the tree search explores various combinations of formal and informal definitions.

This tree search strategy significantly enhances the robustness of \tool{}.
When one candidate formalization fails validation, \tool{} can explore other candidates in the worklist.
In our implementation, \tool{} also employs a caching mechanism to avoid redundant computations during the tree search.
We keep track of previously refined formal definitions and reuse them when the same informal definition is
required to be formalized again.

%% file: figure/overview.io.spec.tex
{\small
\setlength{\fboxsep}{1pt}
\begin{align*}
  \colorbox{bgblue}{{\textit{Spec}}(\textit{n, m, }\textit{depot, possible, x, y})}  \equiv & ~~\big(\textit{possible} \to \big(\textit{ValidPos}(\textit{x}, \textit{y}, \textit{n}, \textit{m}) \land \textit{WipesAll}(x, y, n, m, \textit{depot})\big)\big) \land \\[-0.35em]
                                                                                            & ~~\big(\neg \textit{possible} \to (\forall r,c. \textit{ValidPos}(r, c, n, m) \to
  \neg \textit{WipesAll}(r, c, n, m, \textit{depot})\big)                                                                                                                                                                                                             \\
  \colorbox{bggreen}{\textit{ValidPos}(\textit{r, c, n, m})}                 \equiv         & ~~(1 \leq \textit{r} \leq \textit{n}) \land (1 \leq \textit{c} \leq \textit{m})                                                                                         \\
  \colorbox{bgyellow}{\textit{WipesAll}(\textit{r, c, n, m, depot})} \equiv                 & ~~\forall i, j. \textit{IsWall}(i, j, n, m, depot) \to \big((i + 1 = \textit{r}) \lor (j + 1 = \textit{c})\big)                                                         \\
  \colorbox{bgred}{$\textit{IsWall}(r, c, n, m, depot)$} \equiv                             & ~~(0 \leq r < \textit{n}) \land (0 \leq c < \textit{m}) \land ({\textit{depot}}[r][c] = ``*")
\end{align*}
}

%% file: src/design.tex
\section{Design}
\label{sec:design}

In this section, we formally define our design of \tool{}.
We first formulate the specification extraction problem (\autoref{sec:spec-extraction}).
Next, we introduce our domain-specific language for writing formal specifications (\autoref{sec:dsl}).
Finally, we present the top-down specification synthesis algorithm (\autoref{sec:core-algorithm}).

\subsection{The Specification Extraction Problem}%
\label{sec:spec-extraction}
Specification extraction aims to generate formal specifications that accurately capture the user's intent expressed in natural language.
Let $\progset{\spec}$ denote a set of programs that satisfy a specification $\spec$.
Given a user intent $\infspec$ in natural language, the problem is to find a corresponding formal specification $\fspec$ expressed
in a formal language $\lang{}$, i.e.,
$
  \progset{\fspec} = \progset{\infspec}.
$
Based on this, we define two properties of a generated formal specification: \emph{soundness} and \emph{completeness}.

An extracted formal specification $\fspec$ is \emph{sound} if $\fspec$ is more restrictive than $\infspec$:
\begin{align*}
  \sound{}(\fspec, \infspec)~~\equiv~~\progset{\fspec} \subseteq \progset{\infspec}.
\end{align*}
However, this property cannot be automatically verified since $\infspec$ is defined in natural language.
Thus we can approximate the soundness by using a set of incorrect input-output pairs $T^{-}$ that do not satisfy the user's intent.
In other words, we can check approximate soundness by ensuring that $\fspec$ rejects all incorrect input-output pairs in $T^{-}$:
\begin{align*}
  \widehat{\sound{}}(\fspec, T^{-})~~\equiv~~\forall (i, o) \in T^{-}.~~\neg \fspec(i, o)
\end{align*}
where $\fspec(i,o)$ denotes
the instantiation of the specification $\fspec$ with input-output pair $(i, o)$.

We extend this definition and reformulate the approximate soundness in terms of satisfiability for practical reasons:
\begin{align*}
  \widehat{\sound{}}(\fspec, T^{-})~~\equiv~~\forall (i, o) \in T^{-}.~~\fspec(i, o) \text{ is UNSAT}
\end{align*}
This formulation allows us to naturally handle partial specifications that include uninterpreted functions.
In addition, when there are no incorrect input-output pairs, we can at least check that the specification is not trivially
true for all inputs:
\begin{align*}
  \widehat{\sound{}}(\fspec, \emptyset)~~\equiv~~\neg \fspec \text{ is SAT}
\end{align*}

An extracted formal specification $\fspec$ is \emph{complete} if $\fspec$ captures all programs satisfying the user intention $\infspec{}$:
\begin{align*}
  \complete{}(\fspec, \infspec)~~\equiv~~\progset{\infspec} \subseteq \progset{\fspec}
\end{align*}
Similarly to soundness, completeness can be approximated using a set of correct input-output pairs $T^{+}$ that satisfy the user's intent.
We extend this definition and formulate the approximate completeness in terms of satisfiability:
\begin{align*}
  \widehat{\complete{}}(\fspec, T^{+})~~\equiv~~\forall (i, o) \in T^{+}.~\fspec(i, o) \text{ is SAT}
\end{align*}
Even if there are no correct input-output pairs, we can at least check that the specification is not contradictory (i.e., always false):
\begin{align*}
  \widehat{\complete{}}(\fspec, \emptyset)~~\equiv~~\fspec \text{ is SAT}
\end{align*}

\tool{} starts from a trivially complete specification and refines it iteratively by adding constraints to the specification.
This design choice is motivated by the observation that users typically provide only correct input-output pairs as test cases.
For example, many widely used AI programming benchmark datasets such as \humaneval{}~\cite{Chen2021c}, \mbpp{}~\cite{Austin2021}, and \apps~\cite{Hendrycks2021}
provide only correct input-output pairs.
This makes it easier to check completeness than soundness.
Thus, our algorithm iteratively strengthens the specifications while maintaining completeness.
In the rest of this paper, we describe our approach based on this design choice.

\subsection{Domain-Specific Language for Specification}%
\label{sec:dsl}
\begin{figure}[t]
  \centering
  \small
  \begin{bnf}[
      colspec = {llcl},
      column{1} = {font = \sffamily},
      column{4} = {font = \ttfamily},
    ]
    $\phi$ : Specification ::= $\delta^+$ ;;
    $\delta$ : Definition ::=
    | def $\mathit{id}(\overrightarrow{\mathit{id} \colon \tau}) \colon \tau \quad \{e\}$
    | def $\mathit{id}(\overrightarrow{\mathit{id} \colon \tau}) \colon (\mathit{id} \colon \tau) \quad \{r\}$
    | def $\mathit{id}(\overrightarrow{\mathit{id} \colon \tau}) \colon \tau \quad \{\mathit{desc}\}$
    ;;

    $r$ : Contract ::= $\langle$req $e$, ens $e\rangle$
    ;;

    $\tau$ : Type ::=
    | int // real // bool // string // char
    | option$[\tau]$ // list$[\tau]$ // tuple$[\vec{\tau}]$ // map$[\tau, \tau]$
    | record$[\overrightarrow{\mathit{id} \colon \tau}]$
    ;;

    $e$ : Expression ::= | $\forall x. e$ // $\exists x. e$ // $\mathit{id}(e)$ // $e \land e$ // $e \lor e$ // $\neg e$ // $e \Rightarrow e$ // $e \Leftrightarrow e$
    | $e + e$ // $e - e$ // $e \times e$ // $e\;/\;e$
    | map$(e, e)$ // filter$(e, e)$ // fold$(e, e, e)$ // len$(e)$ // $\ldots$
    ;;
  \end{bnf}
  \vspace{-0.1in}
  \caption{Our Domain-Specific Language for Writing Formal Specifications}
  \label{fig:dsl-grammar}
\end{figure}

\autoref{fig:dsl-grammar} presents our domain-specific language (DSL) for writing formal specifications.
Our DSL is an extension of the specification language used in Dafny~\cite{Leino2010}.
In particular, we extend Dafny's specification language with a new definition syntax for informal definitions (\textit{desc}).
This allows us to systematically connect informal specifications to formal specifications within a unified framework.

A specification (\textsf{Specification}) is a set of function/predicate definitions.
A specification contains a special top-level predicate \textit{Spec} that takes input and output variables as arguments.
The \textit{Spec} predicate defines the overall behavior of the target program
and is used as the starting point of the specification synthesis process.

A function or predicate definition (\textsf{Definition}) can be written in three different ways:
\begin{enumerate*}
  \item directly defined with expressions ($e$),
  \item specified with preconditions and postconditions ($r$), or
  \item described with only types and natural language descriptions (\textit{desc}).
\end{enumerate*}
Notice that each style of definition serves a different purpose in the specification synthesis process.
The first style is for fully formalized definitions using logical expressions.
The second style also provides formal definitions but allows more abstract
definitions by using contracts (preconditions and postconditions).
This style is useful for defining functions that are complex to express directly
but can be succinctly captured with their preconditions and postconditions.
For example, sorting functions typically have simpler contracts than their full implementations.
The third style is designed to support informal definitions that are not yet formalized.
This feature enables language models to naturally define functions in a top-down manner
without being distracted by low-level details at each refinement step.

\subsection{Top-Down Specification Synthesis with Tree Search}
\label{sec:core-algorithm}

\begin{algorithm}[t]
  \small
  \caption{Top-Down Spec Synthesis Algorithm with Tree Search}%
  \label{alg:top-down-spec-extraction}
  \SetKwInput{Input}{Input}
  \SetKwInput{Output}{Output}
  \SetKw{Break}{break}
  \DontPrintSemicolon{}

  \Input{User intent $\infspec$ in natural language, and sets of correct and incorrect test cases $T^{+}$ and $T^{-}$}
  \Output{Most refined specification $\tuple{\fdef{}}{\infdef{}}$}

  $\pq{} \gets \{\tuple{\emptyset}{\{\infspec\}}\}$\label{line:initialize}\;
  \Repeat{$\textit{maximum refinement iterations}$}{
    $\tuple{\fdef{}}{\infdef{}} \gets \textsf{PriorityDequeue}(\pq{})$\Comment{Most refined specification}\label{line:priority-queue-1}\\
    \If{$\infdef{} = \emptyset$}{
      \Return{$\tuple{\fdef{}}{\emptyset}$}\;
    }
    $\refined{} \gets \refinement(\infspec{})$ \Comment{Refinement using LLM}\label{line:refinement}\\
    \ForEach{$\tuple{\fspec{}}{\infdef{}'} \in \refined$}{
      \Repeat{$\textit{maximum repair iterations}$}{
        $\isvalid{}, \feedback{} \gets \validation(\fspec{}, \fdef{}, \infdef{}', T^{+}, T^{-})$\label{line:validation}\;
        \If{$\isvalid{}$}{
          $\fdef{} \gets \fdef{} \cup \{\fspec{}\}$\;
          $\infdef \gets \infdef{} \cup \infdef{}'$\;
          $\pq{} \gets \pq{} \cup \{\tuple{\fdef{}}{\infdef{}}\}$\;
          \Break{}
        }
        $\tuple{\fspec{}}{\infdef{}'} \gets \repair(\fspec{}, \infdef{}', \feedback{})$\Comment{Repair using LLM}\label{line:repair}\\
      }
    }
  }
  $\tuple{\fdef{}}{\infdef{}} \gets \textsf{PriorityDequeue}(\pq{})$\Comment{Most refined specification}\\
  \Return{$\tuple{\fdef{}}{\infdef{}}$}\;
\end{algorithm}

To effectively explore various refinement paths using LLMs, we incorporate a tree search algorithm into
the basic refinement and validation processes of \tool{}.
Instead of generating a single formal definition candidate at each refinement step,
this tree search generates multiple formal definition candidates and explores them in a prioritized manner.
This section details the algorithm.

\autoref{alg:top-down-spec-extraction} presents the top-down specification synthesis algorithm with tree search.
\tool{} takes a user intent $\infspec$ in natural language and a (possibly empty) set of correct and incorrect input-output pairs $T^{+}$ and $T^{-}$.
The algorithm initializes a priority queue $\pq{}$ with the \emph{root state} consisting of an empty formal definition set
and a singleton set of user intent in natural language (\autoref{line:initialize}).
Each state in the priority queue is represented as a tuple $\tuple{\fdef{}}{\infdef{}}$,
where $\fdef{}$ is a set of formal definitions and $\infdef{}$ is a set of informal definitions in natural language.
The formal and informal definitions in a state together form a \emph{specification candidate},
which shares the same refinement history.

Then, \tool{} iteratively refines informal definitions using a greedy tree search strategy.
For each iteration, we select the \emph{most refined} specification candidate $\tuple{\fdef{}}{\infdef{}}$ from the priority queue $\pq{}$
(\autoref{line:priority-queue-1}).
The degree of refinement is determined by the following partial ordering:
\[
  \tuple{\fdef{}}{\infdef{}} \sqsubseteq \tuple{\fdef{}'}{\infdef{}'} \iff
  |\infdef{}'| < |\infdef{}| \lor (|\infdef{}| = |\infdef{}'| \land |\fdef{}| \le |\fdef{}'|)
\]
That is, we prioritize specification candidates with fewer informal definitions.
Among those with the same number of informal definitions, we prioritize those with more formal definitions.
If there are no remaining informal definitions in a candidate, we return the candidate as the final result.

For the most refined specification candidate $\tuple{\fdef{}}{\infdef{}}$, we refine one informal definition $\infspec{}$
from $\infdef{}$ (\autoref{line:refinement}).
In this process, we query an LLM to generate multiple refined candidates $\tuple{\fspec{}}{\infdef{}'}$ from $\infspec{}$,
where each $\fspec{}$ is a formalization candidate of $\infspec{}$
and each $\infdef{}'$ is an auxiliary natural language definition required to define $\fspec{}$.
This multiple candidate generation allows \tool{} to explore various refinement paths in parallel
via tree search.
In our implementation, we generate \numofcandidates{} different refined candidates.
This process is implemented using structured prompt engineering and lightweight parsing.

Then, we validate each refined candidate $\tuple{\fspec{}}{\infdef{}'}$
using the \validation{} process (\autoref{line:validation}).
We check the well-formedness and well-typedness using our DSL parser and type checker.
If a set of input-output pairs is provided, we also check the consistency of the candidate with the input-output pairs.
For consistency checking, we instantiate the formal definitions with each input-output pair,
while encoding the informal definitions as uninterpreted functions in SMT.\@
At this point, we check the approximated soundness and completeness as defined in~\autoref{sec:spec-extraction}.
Through this process, we can determine whether the current partial specification still has
a chance of being a valid specification according to the given test cases.
If the candidate passes all validation checks, we add the candidate to the priority queue $\pq{}$.
The details of the validation and the SMT encoding are presented in \autoref{sec:spec-validation}.

If the candidate fails any validation check, we repair the candidate using the \repair{} process (\autoref{line:repair}).
The repair process is based on LLMs that utilize the feedback from the \validation{} process.
For the syntax and type checker, we provide the error locations and causes as feedback.
For the consistency check with input-output examples, the failed input-output pairs are provided to the LLM.\@
In our implementation, we repair the candidate up to three times.

In the implementation, we optimize the tree search process by employing a caching mechanism.
\tool{} stores previously refined informal definitions along with their refinement results.
Before refining a new informal definition, we check whether it has already been refined before.
If it has, we directly reuse the cached refinement results instead of querying the LLM again (\autoref{line:refinement}).
We use the type information of the functions and the embeddings of their natural language descriptions as keys for the cache.
We first search for functions with completely matching types in the cache.
Then, we select the refinement result with the highest embedding similarity among the functions with matching types,
where the natural language description embedding exceeds the threshold $\tau$.

\subsection{Continuous Specification Validation}
\label{sec:spec-validation}

\input{figure/encode.tex}
For each validation step, \tool{} encodes specification candidates written in our DSL into SMT formulas.
\autoref{fig:dsl-to-smt-rules} presents the translation rules.
Given a newly refined formal definition $\fspec{}$ and a set of already-formalized definitions $\fdef{}$,
the translation $\TransSpec(\{\fspec{}\} \cup \fdef{})$ encodes the entire specification into a single SMT constraint.
The encoding for each definition is handled by $\TransDef$ which follows the standard encoding for function definitions and contracts.
For informal definitions, we do not attempt to formalize the definitions;
instead, we encode them as uninterpreted functions in SMT.\@

In the presence of input-output pairs, we instantiate the encoded SMT constraints with each pair.
Given a set of correct input-output pairs $T^{+} = \{(i_1, o_1), \ldots, (i_n, o_n)\}$, and a set of incorrect input-output pairs
$T^{-} = \{(i_1', o_1'), \ldots, (i_m', o_m')\}$,
we check whether the current specification candidate is consistent with all the input-output pairs:
\begin{align*}
  \forall (i, o) \in T^{+}. \TransSpec(\{\fspec{}\} \cup \fdef{})(i, o) \text { is SAT}
  \qquad
  \quad
  \forall (i', o') \in T^{-}. \neg \TransSpec(\{\fspec{}\} \cup \fdef{})(i', o') \text { is SAT}
\end{align*}
where $\TransSpec(F)(i, o)$ denotes the SMT formula
obtained by instantiating the input and output variables in $\TransSpec(F)$ with $i$ and $o$, respectively.
The first part ensures that all correct input-output pairs potentially satisfy the specification,
while the second part ensures that all incorrect input-output pairs potentially do not satisfy the specification.

If no input-output pairs are provided, we check the satisfiability of $\TransSpec(\{\fspec{}\} \cup \fdef{})$ (the specification is not contradictory) and
$\neg \TransSpec(\{\fspec{}\} \cup \fdef{})$ (the specification is not trivial).
This check guarantees that there exists at least one input-output pair that satisfies the specification and vice versa.
In other words, it ensures that the specification is not contradictory and not trivial.

Note that our validation guarantees only necessary conditions for the correctness of the specification.
A candidate specification is accepted when it is consistent with the provided test cases.
However, these test cases may be insufficient to fully capture the user's intent.
As a result, the generated specifications may fail to generalize to unseen test cases that are also consistent with
the intended behavior.

%% file: figure/encode.tex
\begin{figure*}[t]
  \[
    \begin{array}{rcl}
      \TransSpec                                      & : & \Spec \to \Cons                                                                                              \\[0.1em]
      \TransSpec(\{f\} \cup F)                        & = & \TransDef(f) \land \TransSpec(F)                                                                             \\
      \TransSpec(\emptyset)                           & = & \true                                                                                                        \\[0.5em]
      \TransDef                                       & : & \Def \to \Cons                                                                                               \\[0.1em]
      \TransDef(\kwdef~f(x:\tau_1):\tau_{2}~\{e\})    & = & \forall x. f(x) = e                                                                                          \\
      \TransDef(\kwdef~f(x:\tau_1):\tau_{2}~\{r \})   & = & \forall x. e_1 \Rightarrow e_2 \quad \text{ where } r = \langle \texttt{req } e_1, \texttt{ens } e_2 \rangle \\
      \TransDef(\kwdef~f(x:\tau_1):\tau_{2}~\{desc\}) & = & \true                                                                                                        \\
    \end{array}
  \]
  \vspace{-0.1in}
  \caption{Transformation rules from our DSL to SMT Expressions. For brevity, we assume that functions have only one argument; the rules can be easily extended to support multiple arguments.}
  \label{fig:dsl-to-smt-rules}
\end{figure*}

%% file: src/evaluation.tex
\section{Evaluation}
We evaluate \tool{} to answer the following four research questions:
\begin{enumerate}[label=\textbf{RQ\arabic*},leftmargin=*]
  \item How effective is \tool{} in generating formal specifications from informal descriptions?
  \item How do the top-down specification synthesis and tree search contribute to the performance of \tool{}?
  \item How does continuous specification validation contribute to the performance of \tool{}?
  \item Can \tool{} be practically applied to detect functional bugs in real-world software?
\end{enumerate}

\subsection{Experimental Setup}

\subsubsection{Implementation}
We implemented \tool{} using Z3~\cite{LeonardodeMoura2008} as the SMT solver, GPT-4.1-mini~\cite{OpenAI2025} as the LLM,
and text-embedding-3-large~\cite{OpenAI2025a} as the embedding model for caching\@.
Our implementation of \tool{} consists of \lines{} of code in Python
including the parser and type checker for our DSL\@.
All the experiments were conducted on a machine with 64 cores of Xeon Gold 6226R CPU and \SI{512}{GB} RAM.\@
We set the timeout for each SMT query to 30 seconds.

\subsubsection{Baselines}
We compare \tool{} with \nltopostcond{}, a state-of-the-art tool that
translates natural language descriptions into postconditions of desired functions~\cite{Endres2024}.
To the best of our knowledge, \nltopostcond{} is the only prior work that directly produces specifications using
natural language descriptions.
\nltopostcond{} uses LLMs to generate postconditions in the form of assertions in the target programming language (e.g., Python, Java).
We use two variants of \nltopostcond{}, each of which employs a different prompting strategy described in their paper,
and a simplified version of \tool{} with minimal validation, called \toolvanilla{}:
\begin{itemize}[leftmargin=*]
  \item \nltopostcondbase{} instructs the LLM to generate detailed postconditions to fully capture the user's intent.
  \item \nltopostcondsimple{} instructs the LLM to generate simple postconditions that capture an aspect of the intent.
  \item \toolvanilla{} is a variant of \tool{} without the top-down specification synthesis and
        continuous specification validation with test cases.
        It generates the entire specification monolithically and performs only syntax, type, and
        logical consistency checking, with up to three repair attempts.

\end{itemize}
For \nltopostcond{}, we used their publicly available artifact and prompts for our experiments.

\subsubsection{Benchmarks}
We evaluated \tool{} on three widely used benchmarks:
\begin{itemize}[leftmargin=*]
  \item \humanevalplus{}~\cite{Liu2023c}: A testcase-enhanced version of \humaneval{}~\cite{Chen2021c}, which is one of the most widely used
        benchmarks for code generation tasks.
        This benchmark contains 164 problems that require implementing basic algorithms and data structures in Python.
  \item \apps{}~\cite{Hendrycks2021}: A dataset of competitive programming problems that require complex algorithmic reasoning,
        data structure manipulation, and mathematical computations.
        We selected 127 problems from \apps{} that have at least 100 test cases.
  \item \defects{}~\cite{Just2014}: A benchmark containing real-world Java software bugs from open-source projects.
        We selected \defectsmethods{} methods from \defectsbugs{} bugs that can be reproduced in Java 8 or later because
        \nltopostcond{} only supports these versions.
\end{itemize}

For \humanevalplus{} and \apps{}, we used the problem descriptions as natural language specifications.
For \defects{}, we extracted the method-level Javadoc comments as natural language specifications.

\subsubsection{Evaluation Criteria}
Since it is challenging to directly evaluate the correctness of generated formal specifications,
we use test cases to evaluate the correctness, as in prior work~\cite{Endres2024}.
However, the AI programming benchmarks, \humanevalplus{} and \apps{}, only provide correct input-output pairs.
To measure the quality of the generated specifications against incorrect input-output pairs,
we generated (likely) incorrect pairs from the correct pairs using a simple heuristic.
Given a set of correct input-output pairs,
we randomly shuffled the outputs to create incorrect pairs and selected 5 such pairs for each input.
We did not use random mutations because they often produce invalid outputs that do not match the expected formats.
Also, we generated multiple incorrect outputs for each input because
a specification may accept multiple correct outputs for a given input.
In this case, a single incorrect output may not be sufficient to determine whether the specification is sound
with respect to the input.

We classify the results into four categories: sound and complete (\tabSC{}), complete only (\tabC{}), sound only (\tabS{}), and wrong (\tabW{}) with respect to the input-output pairs.
Following the definitions in \autoref{sec:spec-extraction}, we define these categories as follows:
\begin{itemize}[leftmargin=*]
  \item A generated specification is \emph{complete} if it is consistent with all correct input-output pairs.
        For \tool{}, we check whether the specification is satisfiable with each pair.
        For \nltopostcond{}, we check whether the assertion holds for each pair.
  \item A generated specification is \emph{sound} if it is inconsistent with more than $X\%$ of the incorrect input-output pairs.
        For \tool{}, we check whether the specification is unsatisfiable with each incorrect pair.
        For \nltopostcond{}, we check whether the assertion is false for each pair.
  \item A generated specification is \emph{wrong} if it is neither complete nor sound.
\end{itemize}
When measuring completeness and soundness of \tool{}, we exclude test cases where the SMT solver times out.
Note that we define soundness in a probabilistic manner because of
the inherent uncertainty in the generated incorrect input-output pairs.
We set $X$ to 50 in our primary experiments
and will discuss the impact of different values of $X$ in \autoref{sec:evaluation-rq1}.


For each AI programming task, we chose three correct input-output pairs
and used them for validation during the specification generation process.
If no input-output pairs are provided, we simply check that the specification is neither contradictory nor trivially true.
We will discuss the impact of continuous specification validation in \autoref{sec:evaluation-rq3}.

\input{figure/evaluation.rq1.table.tex}

\subsection{RQ1. Effectiveness of \tool{} in Formal Specification Generation}
\label{sec:evaluation-rq1}

\begin{figure}
  \begin{subfigure}[t]{0.94\textwidth}
    \fbox{
      \begin{minipage}{\textwidth}
        \sf\footnotesize
        \hlblue{You are given two squares}, one with sides parallel to the coordinate axes, and another one with sides at 45 degrees to the coordinate axes.~\hlblue{Find whether the two squares intersect.}
        \hlgreen{The interior of the square is considered to be part of the square, i.e.\@ if one square is completely inside another, they intersect.}~\hlred{If the two squares only share one common point, they are also considered to intersect.}

        \textbf{Example}\\
        Input: \texttt{([(0, 0), (6, 0), (6, 6), (0, 6)], [(1, 3), (3, 5), (5, 3), (3, 1)])}\\
        Output: \texttt{``YES''}
      \end{minipage}
    }
    \vspace{-0.1in}
    \caption{}
    \label{fig:example.apps.nl}
  \end{subfigure}
  \scriptsize
  \begin{subfigure}[t]{\textwidth}
\begin{lstlisting}[language=DSL]
def |||\hlblue{\texttt{Spec}}|(sq1: list[tuple[int, int]], sq2: list[tuple[int, int]], res: string) {
    var intersect =
        ∃ v :: (v in sq1 ∧ InPolygon(sq2, v)) ∨
        ∃ v :: (v in sq2 ∧ InPolygon(sq1, v)) ∨
        EdgesIntersect(sq1, sq2)
    if intersect then (res == "YES") else (res == "NO")
}

def |||\hlgreen{\texttt{InPolygon}}|(poly: list[tuple[int, int]], pt: tuple[int, int]) {
    var n = len(poly)
    ∃ i :: (0 <= i < n ∧ OnSegment(poly[i], pt, poly[((i + 1) % n)])) ∨ (RayIntersections(poly, pt) % 2 == 1)
}

def |||\texttt{\hlgreen{On}\hlred{Segment}}|(p: tuple[int, int], q: tuple[int, int], r: tuple[int, int]) { ... }
def |||\hlgreen{\texttt{RayIntersections}}|(poly: list[tuple[int, int]], pt: tuple[int, int]) -> (count: int) { ... }
def |||\hlgreen{\texttt{RayIntersectsSegment}}|(p1: tuple[int, int], p2: tuple[int, int], q: tuple[int, int]) { ... }
def |||\texttt{\hlgreen{Edges}\hlred{Intersect}}|(p1: list[tuple[int, int]], p2: list[tuple[int, int]]) { ... }
def |||\texttt{\hlgreen{EdgePair}\hlred{Intersect}}|(p1: tuple[int, int], p2: tuple[int, int], q1: tuple[int, int], q2: tuple[int, int]) { ... }
def |||\hlgreen{\texttt{Orien}}\hlred{\texttt{tation}}|(p: tuple[int, int], q: tuple[int, int], r: tuple[int, int]) { ... }
\end{lstlisting}
    \vspace{-0.1in}
    \caption{}
    \label{fig:example.apps.expecto}
  \end{subfigure}

  \begin{subfigure}[t]{\textwidth}
\begin{lstlisting}[language=Python]
# Unsound specification generated by the Base and Simple strategy of NL2Postcond
assert result.upper() in {"YES", "NO"}
\end{lstlisting}
    \vspace{-0.1in}
    \caption{}
    \label{fig:example.apps.nl2postcond}
  \end{subfigure}
  \vspace{-0.1in}
  \caption{A problem from \apps{} \subref{fig:example.apps.nl} and
    the simplified specification generated by \tool{} \subref{fig:example.apps.expecto} and \nltopostcond{} \subref{fig:example.apps.nl2postcond}.
    The full definition of the generated specification is available in the appendix.
  }
  \label{fig:example.apps.problem.statement}
\end{figure}

We evaluate the effectiveness of \tool{} in extracting formal specifications from natural language descriptions
on the \humanevalplus{} and \apps{} benchmarks.
We compare the quality of specifications (i.e., soundness and completeness) generated by \tool{} with that of specifications generated by
\toolvanilla{} and the variants of \nltopostcond{}.
\autoref{tab:rq1-performance} shows the experimental results.

\tool{} outperforms \toolvanilla{} and \nltopostcond{} on both benchmarks.
For \humanevalplus{}, \tool{} generates \heplusimpvanilla{}, \heplusimpbase{} and \heplusimpsimple{} more sound-and-complete (\tabSC{}) results compared to
\toolvanilla{} and each variant of \nltopostcond{}, respectively.
For \apps{}, which contains more complex problems,
\tool{} more significantly outperforms \toolvanilla{} and \nltopostcond{}.
\tool{} generates \appsimpvanilla{}, \appsimpbase{} and \appsimpsimple{} more sound-and-complete results compared to
\toolvanilla{} and each variant of \nltopostcond{}, respectively.

\nltopostcondsimple{} produces a high number of complete-only (\tabC{}) specifications for both benchmarks.
This is mainly because \nltopostcondsimple{} often generates weak specifications that accept most input-output pairs.
\autoref{fig:example.apps.problem.statement} illustrates an example 
from \apps{} that shows this point.
This problem requires sophisticated geometric reasoning to determine whether two squares intersect.
Notice that the prompting strategy of \nltopostcondsimple{} instructs the LLM to generate simple postconditions.
This in turn leads to the generation of a trivial specification that always returns true.
In contrast, \tool{} successfully generates a specification that captures the intended behavior of the problem.


\toolvanilla{} produces more wrong (\tabW{}) specifications than both \tool{} and \nltopostcond{}.
\toolvanilla{} requires the LLM to generate the full specification in one shot, which imposes a substantial reasoning burden on the model.
Using a dedicated DSL further increases this burden,
as LLMs often struggle with unfamiliar formal languages~\cite{Cao2025, Le-Cong2025}.
As a result, \toolvanilla{} often produces ill-formed outputs, even after three repair attempts.
In contrast, \tool{} uses a top-down specification synthesis algorithm to decompose the task,
reducing the LLM's reasoning burden and improving reliability.
We further discuss the effectiveness of the top-down specification synthesis in \autoref{sec:evaluation-rq2}.

\tool{} produced fewer sound-only (\tabS{}) specifications than \toolvanilla{} and \nltopostcond{}.
This is mainly because of our top-down specification synthesis approach combined with continuous validation.
The top-down approach starts from a maximally permissive specification (i.e., trivially complete) and incrementally refines
the specification to obtain more soundness.
After each refinement, we verify that the refined specification is still consistent with all provided test cases.
Consequently, it is more likely for \tool{} to generate complete-only specifications than sound-only specifications.

Instead, \nltopostcondbase{} often generates overly restrictive specifications.
Recall that the prompting strategy of \nltopostcondbase{} instructs the LLM to generate detailed postconditions.
This often leads the LLM to include too many constraints in the specification,
some of which may conflict with each other.
This problem is especially pronounced in \apps{}, which contains complex programming tasks.

\begin{figure}
  \centering
  \includegraphics[width=0.8\textwidth]{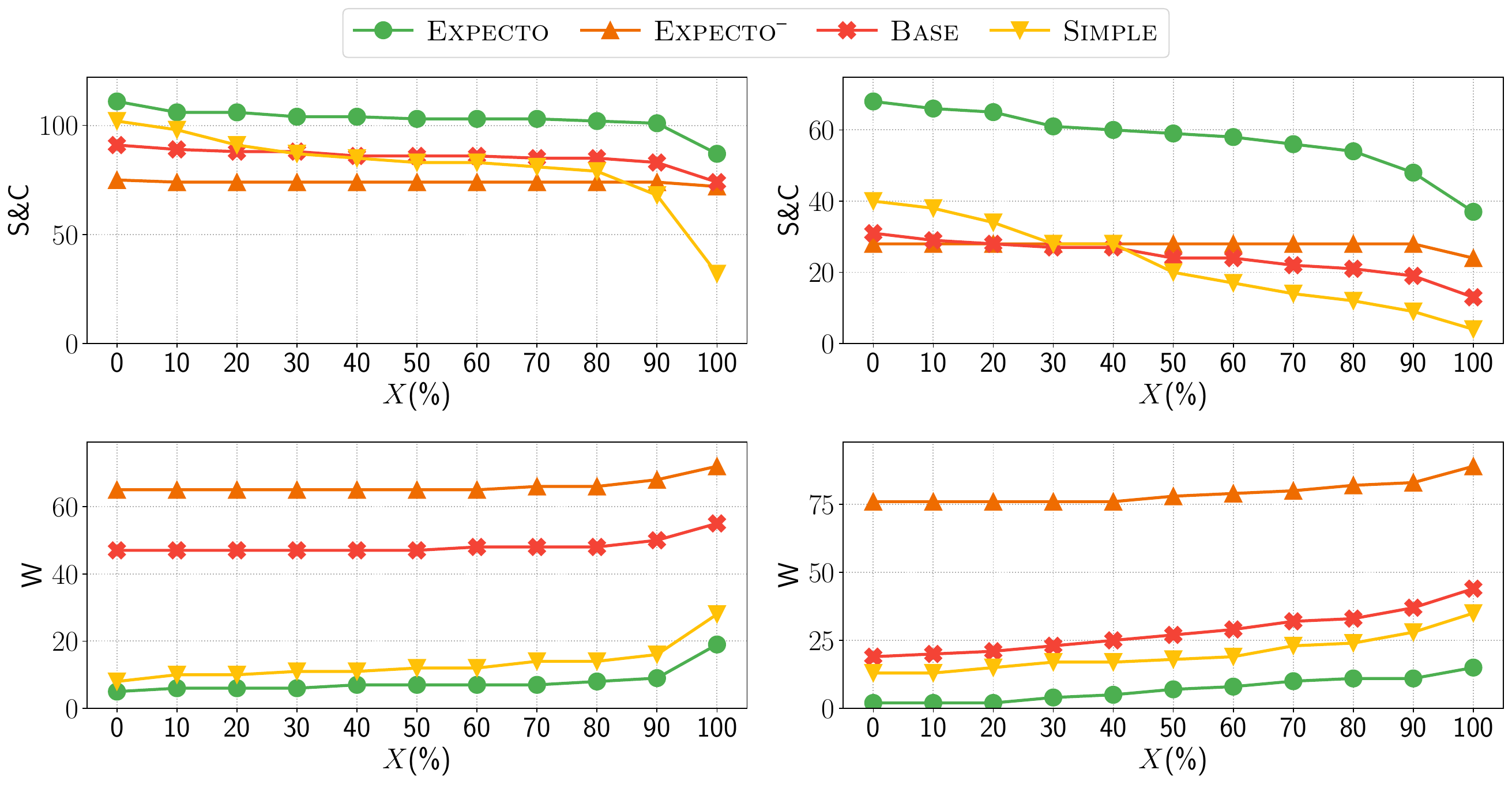}
  \vspace{-0.1in}
  \caption{The quality of specifications generated by each tool under different soundness threshold values $X$}
  \label{fig:evaluation.thresholds}
\end{figure}

We also evaluate the performance of \tool{}, \toolvanilla{} and \nltopostcond{} under different soundness threshold values $X$.
\autoref{fig:evaluation.thresholds} shows that \tool{} outperforms \nltopostcond{} across all thresholds on both benchmarks.
The \toolvanilla{} and \nltopostcondbase{} strategies of \nltopostcond{} basically show a large number of \tabW{} specifications
even when the threshold is low (e.g., $X = 0$).
This is because the specifications are often overly restrictive, so they also reject correct input-output pairs.
They also contain errors in the specification itself (syntax errors, type errors, etc.).
\nltopostcondsimple{} shows relatively better performance than \nltopostcondbase{}
at low thresholds.
However, as the threshold increases, the number of \tabSC{} specifications sharply decreases
while the number of \tabW{} specifications sharply increases.
This indicates that the generated specifications are not strong enough to reject incorrect input-output pairs.
In contrast, \tool{} generates fewer \tabW{} specifications than both variants of \nltopostcond{} across all thresholds.
Even at high thresholds (e.g., $X=100$), the number of sound-and-complete specifications generated by \tool{} remains relatively stable.
This indicates that the generated specifications effectively prevent incorrect behaviors, while still capturing the intended functionality.



In summary, the results demonstrate that \tool{} generates more accurate formal specifications from natural language descriptions
than both \toolvanilla{} and \nltopostcond{}.
This is mainly because \tool{} can effectively decompose complex specification generation tasks into smaller sub-tasks
using our top-down approach.
This is especially beneficial for complex problems like \apps{} that require sophisticated reasoning.

\subsection{RQ2. Effectiveness of the Top-Down Specification Synthesis with Tree Search}
\label{sec:evaluation-rq2}
\begin{figure}[t]
  \centering
  \vspace{-0.2in}
  \includegraphics[width=0.7\textwidth]{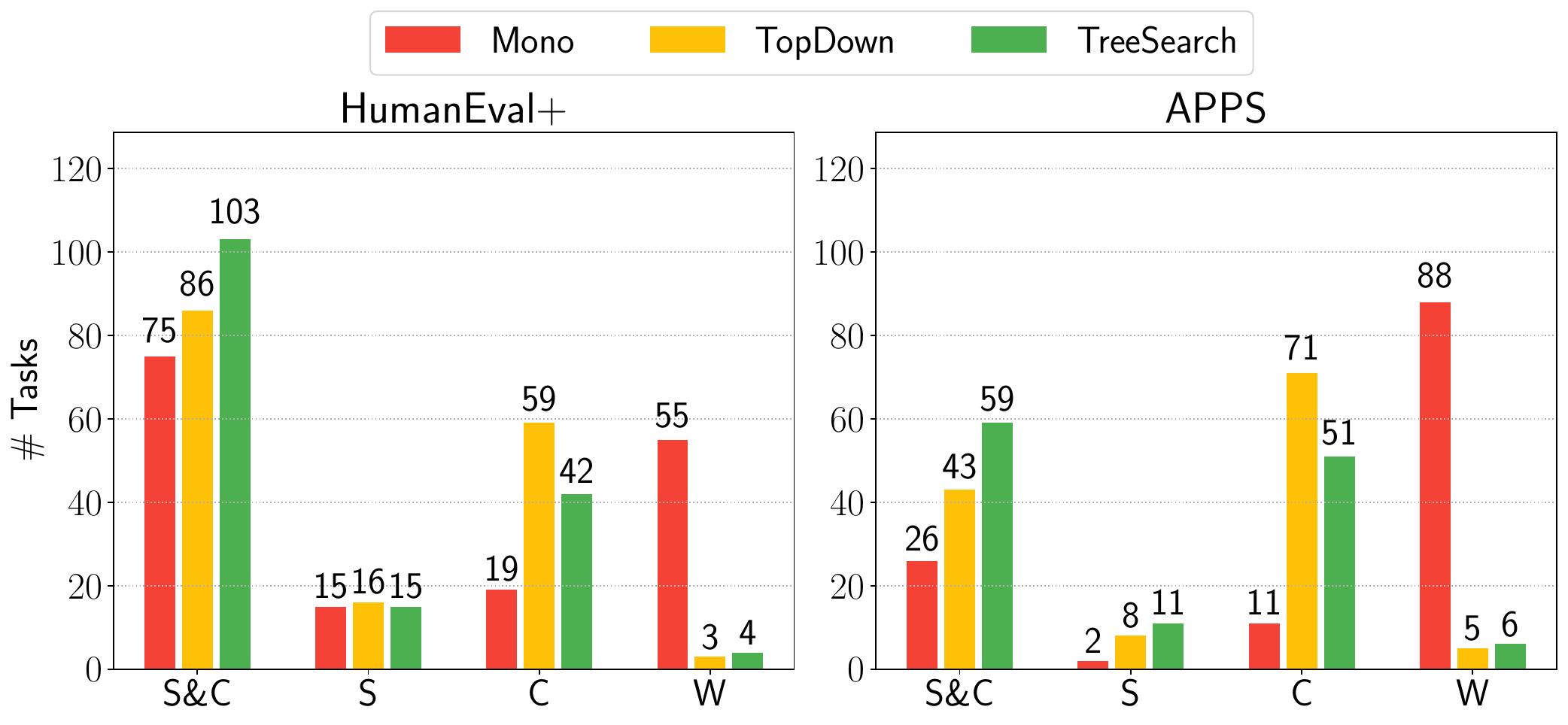}
  \vspace{-0.1in}
  \caption{Comparison of the effectiveness of top-down specification synthesis and tree search in \tool{}.}
  \label{fig:evaluation.tree.search.ablation.graph}
\end{figure}

In this section, we evaluate the effectiveness of the two key components of \tool{}:
the top-down specification synthesis and tree search.
To measure the impact of each component, we instantiate two ablated versions of \tool{}:
(1) \mono: a version that monolithically generates the entire specification in a single step using LLMs. We use few-shot prompting with three examples to guide the generation.
(2) \topdown: A version that generates specifications using the top-down approach without tree search.
Both versions still use the same validation process as \tool{} using syntax and type checking, as well as
consistency checking with test cases, allowing up to three repair attempts.
We compare these ablated versions with the full version of \tool{} that uses both top-down specification synthesis and tree search
(\treesearch).

\autoref{fig:evaluation.tree.search.ablation.graph} shows the effectiveness of our strategy.
First, \topdown{} significantly reduces the number of wrong (\tabW{}) specifications compared to \mono{}.
The number of wrong specifications decreases by 94.5\% in \humanevalplus{} and by 94.3\% in \apps{} after applying top-down specification synthesis.
This is mainly because the top-down approach breaks down the complex task of generating a full specification
into smaller, manageable sub-tasks.
This decomposition allows the LLM to focus on generating specific parts of the specification at each step,
leading to more accurate results.

Additionally, the tree search with three samples improves the number of sound-and-complete (\tabSC{}) specifications
compared to \topdown{}.
The number of sound-and-complete specifications increases by 19.8\% in \humanevalplus{} and by 37.2\% in \apps{} after applying tree search.
This improvement occurs because the tree search explores multiple refinement paths during specification generation.
\topdown{} follows only a single path determined by the initial predictions of the LLM
and stops refining the specification once it encounters an invalid path.
This leads to generating a larger number of complete-only (\tabC{}) specifications.
In contrast, the tree search explores various possible refinements in parallel
and continues refining specifications along different paths even if some paths become invalid.
This capability enables it to generate more sound specifications, leading to an overall increase in sound-and-complete specifications.

\input{figure/evaluation.rq2.llm.calls.tex}

\autoref{tab:llm-call-summary} reports the average number of LLM calls for each variant.
The results show that the \topdown{} improves robustness over \mono{}
without substantially increasing the number of LLM calls.
Although \topdown{} performs iterative refinement,
it requires only about 1--2 more LLM calls than \mono{} for each benchmark.
This is because \mono{} often introduces syntax, type, and logical errors that trigger subsequent repair attempts.
In contrast, the refinement step of \topdown{} is simpler and less error-prone, leading to fewer repairs.

The increase in the number of LLM calls from \topdown{} to \treesearch{} mainly comes from broader exploration of refinement paths.
While \topdown{} follows a single path determined by the initial predictions of the LLM,
\treesearch{} generates multiple candidates for each refinement step.
This allows \tool{} to continue refining specifications along different paths even if some paths become invalid.
As a result, \treesearch{} not only uses more LLM calls for repairs at each refinement,
but also performs more refinements than \topdown{}.




In summary, both the top-down specification synthesis and the tree search significantly contribute to the performance of \tool{}.
The top-down approach effectively decomposes complex specification generation tasks.
This substantially reduces the likelihood of generating incorrect specifications.
The tree search further improves the quality of generated specifications
by exploring multiple refinement paths.
This results in more sound-and-complete specifications.

\subsection{RQ3. Impact of Continuous Specification Validation on Specification Generation}
\label{sec:evaluation-rq3}

\begin{figure}
  \centering
  \includegraphics[width=0.7\textwidth]{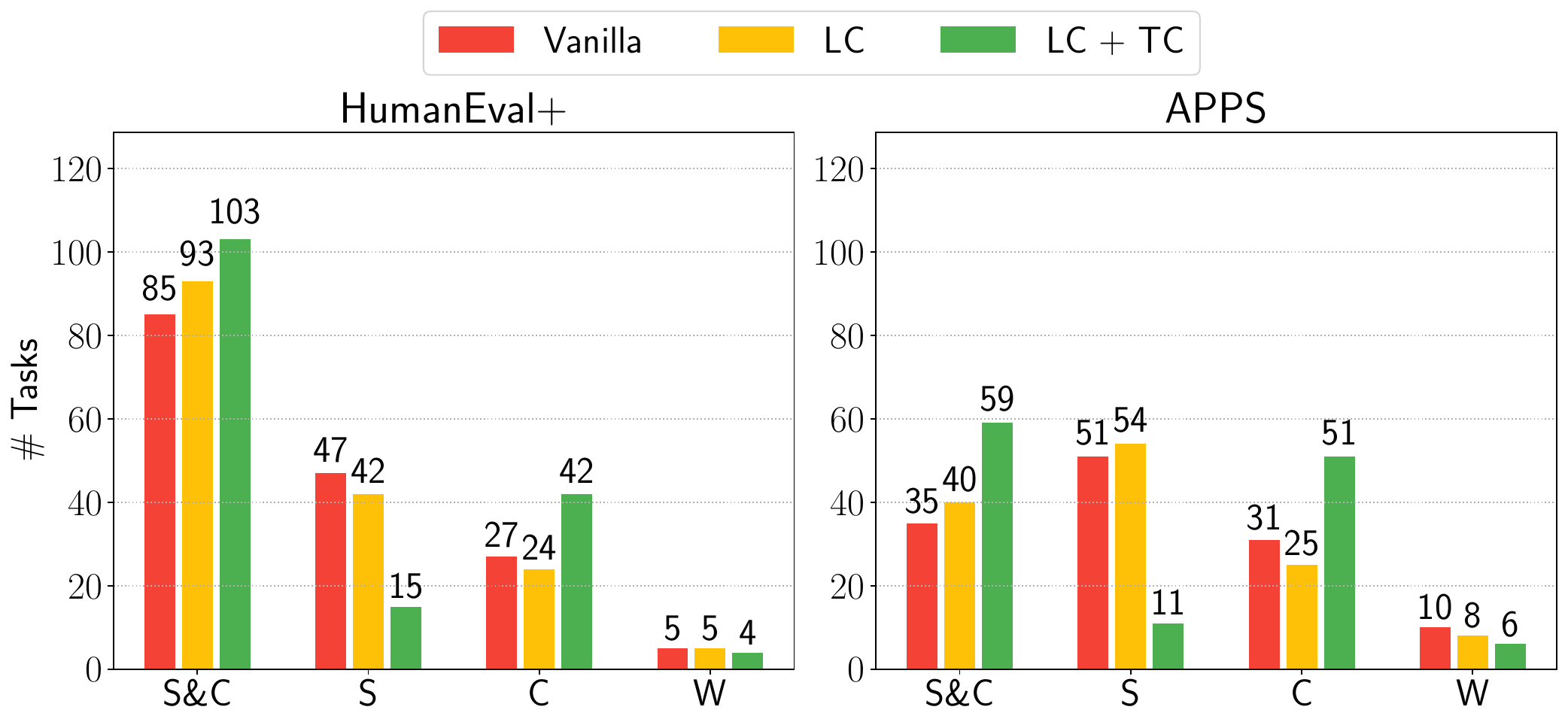}
  \vspace{-0.1in}
  \caption{Comparison of the impact of continuous specification validation.}
  \label{fig:evaluation.testcase.ablation.graph}
\end{figure}

We measure the impact of continuous specification validation in \tool{}.
As described in \autoref{sec:spec-validation},~\tool{} can use user-provided test cases during specification generation.
Given a set of test cases,~\tool{} continuously checks whether the partially generated specification is consistent with them.
Even when no test cases are provided,~\tool{} still checks logical consistency using an SMT solver to ensure that the specification is neither contradictory nor trivially true.
To measure the impact of continuous specification validation, we instantiate two ablated versions of \tool{}:
(1) \vanilla{}: a version that relies solely on syntax and type checking.
(2) \lc{}: a version that performs only logical consistency checking.
We compare these ablated versions with the full version of \tool{}, \lctc{}, which performs all checks, including test-case-based validation.
For each setting, we use \treesearch{} for specification synthesis.
\autoref{fig:evaluation.testcase.ablation.graph} shows the results of the ablation study.

\begin{figure*}[t]
  \centering
  \begin{subfigure}[t]{0.94\textwidth}
    \input{figure/expecto.example.smt.nl.tex}
    \caption{}
    \label{fig:expecto.example.smt.nl}
  \end{subfigure}
  \begin{subfigure}[t]{\textwidth}
    \centering
\begin{lstlisting}[language=DSL]
def Spec(a: int, b: int, c: int, out: int) {
    |||\hlgreen{(1 <= a <= 100) $\land$ (1 <= b <= 100) $\land$ (1 <= c <= 100)}| ∧ |||\hlblue{(out == (Sum(a, b, c) \% 1073741824))}|
}

def |||\hlblue{Sum}|(a: int, b: int, c: int) {
    fold_i(lambda (i_idx: int, x: int, _) =
        (x + fold_i(lambda j_idx: int, y: int, _) =
            (y + fold_i(lambda (k_idx: int, z: int, _) =
                (z + |||\hlyellow{DivisorCount}|(|||\hlblue{i\_idx * j\_idx * k\_idx}|)), 0, [1..c])), 0, [1..b]), 0, [1..a]);
}

def |||\hlyellow{DivisorCount}|(n: int) { fold(lambda (acc: int, d: int) = (acc +(if (n % d == 0) then 1 else 0)), 0, [1..n]); }
\end{lstlisting}
    \caption{}
    \label{fig:expecto.example.smt.without_smt}
  \end{subfigure}
  \caption{An example illustrating the impact of logical consistency checking.}
  \label{fig:expecto.example.smt}
\end{figure*}

Notice that \vanilla{} already outperforms \nltopostcond{}.
It shows a similar number of \tabSC{} specifications as \nltopostcond{} for \humanevalplus{} (85 vs. 86)
and a significantly higher number of \tabSC{} specifications for \apps{} (35 vs. 24).
Also, \vanilla{} generates fewer \tabW{} specifications than \nltopostcond{} for both benchmarks.
This demonstrates the effectiveness of our approach even with minimal validation.

\lc{} highlights the impact of logical consistency checking.
\lc{} produces 9.4\% more \tabSC{} specifications than \vanilla{} for \humanevalplus{} and 14.3\% more for \apps{}.
\autoref{fig:expecto.example.smt} shows a contradictory specification generated by \vanilla{}.
The specification is defined by using \texttt{fold\_i}, whose first parameter is the 0-based index of the list.
Thus, initially, \texttt{i\_idx = j\_idx = k\_idx = 0} and \texttt{DivisorCount(i\_idx*j\_idx*k\_idx)} evaluates to \texttt{DivisorCount(0)}.
However, \texttt{DivisorCount(n)} is defined using the range \texttt{[1..n]}.
Thus, \texttt{DivisorCount(0)} is undefined because the range \texttt{[1..0]} is contradictory.
\lc{} can prune such cases through logical consistency checking.


While test cases are not strictly required by \tool{}, their availability helps improve robustness by preventing trivial errors.
In our experiments, \lctc{} generates 10.8\% more \tabSC{} specifications than \lc{} for \humanevalplus{} and 47.5\% more for \apps{}.
From the user's perspective, this provides a practical mechanism to enhance the robustness of specification generation
by providing additional test cases.
For critical systems that demand high assurance, users can further strengthen the robustness of
generated specifications by providing a larger set of test cases.


In summary, \tool{} shows reasonably high performance even without test cases.
Moreover, a few test cases significantly improve the quality of generated specifications.
Note that we provide only three test cases for each problem, which is a reasonable amount for users to write manually.
This indicates that \tool{} can be effectively used in practice with minimal user effort.

\subsection{RQ4. Effectiveness of \tool{} for Bug Detection in Real-World Software}
\label{sec:evaluation-rq4}

\input{figure/evaluation.defects4j.tex}

We evaluate the effectiveness of \tool{} for bug detection on the \defects{} benchmark, compared to \nltopostcond{}.
Among the various types of bugs in \defects{},
we selected assertion violation bugs as they represent inconsistencies between the intended specification
and actual implementation.
We only consider bugs that are reproducible in Java 8 or later because \nltopostcond{} depends on those Java versions.
In total, we collected \defectsmethods{} methods involved in \defectsbugs{} bugs.

Following the prior work~\cite{Endres2024},
we measure the quality of specifications of the collected methods
using the provided unit tests.
To generate a specification for a method, we provided its Javadoc comment, source code,
and method signatures written in our DSL as input prompts to \tool{}.
For \nltopostcond{}, we used the same prompt as in their artifact, which includes the Javadoc comment, source code,
and relevant method signatures.

Unlike \nltopostcond{}, which generates assertions in Java,
the current implementation of \tool{} does not support using Java objects and methods in specifications.
Therefore, we execute the unit tests provided in \defects{} and serialize the input and output state of the target method.
Then we evaluate the correctness of the generated specifications based on the serialized input-output pairs.

We evaluate the performance using a similar criterion as before, but with a focus on bug detection capability.
Unlike \apps{} and \humanevalplus{}, \defects{} explicitly provides both bug-triggering and correct unit tests.
Thus, we consider a specification \emph{sound} if it detects the bug using
at least one of the bug-triggering unit tests.
We use the same definitions for the other categories:
a specification is considered \emph{complete} if it accepts all passing unit tests, and \emph{wrong} otherwise.

As shown in~\autoref{tab:defects4j-performance}, \tool{} generates 42 \tabSC{} specifications, significantly outperforming
\nltopostcondbase{} (6) and \nltopostcondsimple{} (14).
Both \nltopostcondbase{} and \nltopostcondsimple{} generate a large number of \tabW{} specifications (218 and 172, respectively).
They often generate incorrect assertions because
the target method implements complex logic involving object states and side effects.
Moreover, many of the specifications generated by \nltopostcond{} fail to compile due to using undefined variables, attributes, or methods.
In contrast, \tool{} generates only 34 \tabW{} specifications
as the validation process prevents such simple compile errors
and the top-down synthesis effectively handles complex logic.
For \tabS{} specifications, both variants of \nltopostcond{} generate a larger number of specifications (53 and 95)
than \tool{} (24).
This is because most specifications generated by \nltopostcond{} are logically incorrect, causing assertion errors in most correct cases.

\begin{figure}
  \begin{subfigure}[t]{\textwidth}
\begin{lstlisting}[language=Java]
/**
 * |||\hlblue{Returns an exact representation of the Binomial Coefficient, "n choose k",}|
 * the number of k-element subsets that can be selected from an n-element set.
 * |||\hlgreen{* Preconditions:}|
 * |||\hlgreen{- 0 <= k <= n }| |||\hlyellow{(otherwise IllegalArgumentException is thrown)}|
 * |||\hlgreen{- The result is small enough to fit into a long. The largest value of n for which all coefficients}|
 *   |||\hlgreen{are < Long.MAX\_VALUE is 66. If the computed} \hlyellow{value exceeds Long.MAX\_VALUE an ArithmeticException is thrown.}|
 * ...
 */
public static long binomialCoefficient(final int n, final int k) {
    if (n < k) throw new IllegalArgumentException("must have n >= k for binomial coefficient (n,k)");
    if (n < 0) throw new IllegalArgumentException("must have n >= 0 for binomial coefficient (n,k)");
    if ((n == k) || (k == 0)) return 1;
    if ((k == 1) || (k == n - 1)) return n;
    long result = Math.round(binomialCoefficientDouble(n, k));
    if (result == Long.MAX_VALUE) throw new ArithmeticException("result too large to represent in a long integer");
    return result;
}
\end{lstlisting}
    \caption{}
    \label{fig:defects4j.example.java}
  \end{subfigure}
  \par\bigskip
  \begin{subfigure}[t]{\textwidth}
\begin{lstlisting}[language=DSL]
def Spec(param: record[k: int, n: int], entry_self: option[nonetype],
            exit_self: option[nonetype], ret: option[int]) -> bool {
    var n, k = param.n, param.k;
    |||\hlgreen{var valid\_input: bool = n >= 0 $\land$ 0 <= k $\land$ k <= n $\land$ n <= 66;}|
    valid_input ==> (is_some(ret) ∧ unwrap(ret) == BinomialCoefficient(n, k) ∧ unwrap(ret) >= 0) ∧
    |||\hlyellow{$\neg$valid\_input ==> is\_none(ret)}|
}

def |||\hlblue{\texttt{BinomialCoefficient}}|(n: int, k: int) -> int { Factorial(n) / (Factorial(k) * Factorial(n - k)) }

def |||\hlblue{\texttt{Factorial}}|(x: int) -> int { if x == 0 then 1 else product([1 .. x]) }
\end{lstlisting}
    \caption{}
    \label{fig:expecto.defects4j.spec}
  \end{subfigure}
  \par\bigskip
  \begin{subfigure}[t]{\textwidth}
\begin{lstlisting}[language=Java,morekeywords={assert}]
// Specification generated by the Base strategy of NL2Postcond
assert (0 <= k && k <= n) && ( (k == 0 || k == n) ? (returnValue == 1) : (k == 1 || k == n - 1) ?
              (returnValue == n) : returnValue == factorial(n) / (factorial(k) * factorial(n - k)) );

// Specification generated by the Simple strategy of NL2Postcond
assert returnValue >= 1;
\end{lstlisting}
    \caption{}
    \label{fig:nl2postcond.defects4j.wrong}
  \end{subfigure}
  \vspace{-0.1in}
  \caption{A buggy method from \defects{} (Math-92) \subref{fig:defects4j.example.java},
    a bug-detectable specification generated by \tool{} \subref{fig:expecto.defects4j.spec},
    and an insufficient specification generated by \nltopostcond{} \subref{fig:nl2postcond.defects4j.wrong}.}
  \label{fig:expecto.defects4j}
\end{figure}

\autoref{fig:expecto.defects4j} shows an example of a bug-detectable specification generated by \tool{}.
The bug occurs because of integer overflow during the multiplication process when a large value of \texttt{n} is given as input.
The precondition and exceptions are written in the Javadoc comment (\hlgreen{green box}, \hlyellow{yellow box}).
Our specification accurately captures the precondition with the definition of the binomial coefficient function within
the range that satisfies the precondition (\hlblue{blue box}).
In contrast, the assertion generated by \nltopostcondbase{} naively calculates the binomial coefficient without considering integer overflow during multiplication and checks the precondition insufficiently (it misses the constraint that $n$ is less than or equal to 66).
\nltopostcondsimple{}'s assertion just checks that \texttt{returnValue} is greater than or equal to 1, which is insufficient for bug detection.

Overall, \tool{} generated \newdefectsimp{} more \tabSC{} specifications than \nltopostcond{}.
This demonstrates that \tool{} can generate specifications not only for competitive programming problems
but also for real-world software with complex logic.
We expect that \tool{}'s performance can be further improved by introducing more effective preprocessing methods, such as smart serialization through static analysis (e.g., including only fields that are read or written by the target method).

%% file: figure/evaluation.rq1.table.tex
\begin{table}[t]
  \centering
  \small
  \caption{Performance of \tool{} on the \humanevalplus{} and \apps{} benchmarks}
  \vspace{-0.1in}
  \label{tab:rq1-performance}
  \begin{tabular}{lcrrrr}
    \toprule
    \textbf{Benchmark}                & \multicolumn{1}{c}{\textbf{Result}} & \multicolumn{1}{c}{\tool{}} & \multicolumn{1}{c}{\toolvanilla{}} & \multicolumn{1}{c}{\nltopostcondbase} & \multicolumn{1}{c}{\nltopostcondsimple{}} \\
    \midrule
    \multirow{4}{*}{\humanevalplus{}} & \tabSC{}                            & 103                         & 74                                & 86                                    & 83                                        \\
                                      & \tabS{}                             & 15                          & 19                                & 17                                    & 16                                        \\
                                      & \tabC{}                             & 42                          & 12                                & 14                                    & 53                                        \\
                                      & \tabW{}                             & 4                           & 59                                & 47                                    & 12                                        \\
    \midrule
    \multirow{4}{*}{\apps{}}          & \tabSC{}                            & 59                          & 28                                & 24                                    & 21                                        \\
                                      & \tabS{}                             & 11                          & 19                                & 61                                    & 26                                        \\
                                      & \tabC{}                             & 51                          & 8                                 & 17                                    & 62                                        \\
                                      & \tabW{}                             & 6                           & 72                                & 25                                    & 18                                        \\
    \bottomrule
  \end{tabular}
\end{table}

%% file: figure/evaluation.rq2.llm.calls.tex
\begin{table}[t]
  \centering
  \caption{Average number of LLM calls per benchmark problem for \mono{}, \topdown{}, and \treesearch{}.}
  \vspace{-0.1in}
  \small
  \label{tab:llm-call-summary}
  \begin{tabular}{lrrr}
    \toprule
    \textbf{Benchmark} & \multicolumn{1}{c}{\textsf{Mono}} & \multicolumn{1}{c}{\textsf{TopDown}} & \multicolumn{1}{c}{\textsf{TreeSearch}} \\
    \midrule
    \humanevalplus{}   & 2.59                              & 4.26                                 & 19.07                                   \\
    \apps{}            & 3.47                              & 5.66                                 & 27.29                                   \\
    \bottomrule
  \end{tabular}
\end{table}

%% file: figure/expecto.example.smt.nl.tex
\fbox{
  \begin{minipage}[t]{\textwidth}
    \sf\footnotesize
    Let's denote \hlyellow{$d(n)$ as the number of divisors of a positive integer $n$}. You are given three integers $a$, $b$, and $c$.
    \hlblue{Your task is to calculate $\sum_{i = 1}^{a} \sum_{j = 1}^{b} \sum_{k = 1}^{c} d(i \cdot j \cdot k)$ and find the sum modulo $1073741824$ ($2^{30}$).}
    \hlgreen{The first line contains three space-separated integers $a$, $b$, and $c$ ($1 \leq a, b, c \leq 100$).}
    Print a single integer -- \hlblue{the required sum modulo $2^{30}$}

    \textbf{Example}\\
    Input: \texttt{(2, 2, 2)}\\
    Output: \texttt{20}
  \end{minipage}
}

%% file: figure/evaluation.defects4j.tex
\begin{table}[t]
  \centering
  \caption{Performance on the \defects{} benchmark}
  \vspace{-0.1in}
  \small
  \label{tab:defects4j-performance}
  \begin{tabular}{lcrrr}
    \toprule
    \multicolumn{1}{c}{\textbf{Benchmark}} & \multicolumn{1}{c}{\textbf{Result}} & \multicolumn{1}{c}{\tool{}} & \multicolumn{1}{c}{\nltopostcondbase{}} & \multicolumn{1}{c}{\nltopostcondsimple{}} \\
    \midrule
    \multirow{4}{*}{\defects{}}            & \tabSC{}                            & 42                          & 6                                       & 14                                        \\
                                           & \tabS{}                             & 24                          & 53                                      & 95                                        \\
                                           & \tabC{}                             & 401                         & 224                                     & 220                                       \\
                                           & \tabW{}                             & 34                          & 218                                     & 172                                       \\
    \bottomrule
  \end{tabular}
\end{table}

%% file: src/related.tex
\section{Related Work}%
\label{sec:related}

\paragraph{Autoformalization}
There has been growing interest in converting natural language descriptions into formal specifications,
a process often referred to as \emph{autoformalization}.
Initially developed in the context of mathematics~\cite{Wu2022,Zhou2024,Hu2025},
researchers have since explored this technique across various domains including
mobile AI agents~\cite{Lee2025,Wang2026},
temporal logic~\cite{Cosler2023},
and code generation~\cite{Endres2024}.
However, most of the existing techniques heavily rely on the reasoning capabilities of LLMs using prompt engineering or
retrieval-augmented generation (RAG).
In contrast, \tool{} introduces a systematic approach that gradually refines specifications through
a top-down synthesis process.
We demonstrated that this structured approach significantly improves the accuracy
and robustness of the generated specifications compared
to direct generation methods.

Our work is complementary to prior research on automatic proof generation for code.
These techniques typically aim to generate formal specifications and proofs
for existing code snippets~\cite{Wen2024, Ma2025, Yang2025a, Mugnier2025}.
Recently, \citet{Sun2024} proposed \clover{}, which
generates code, specifications, and proofs simultaneously from natural language.
\clover{} adopts a monolithic specification generation strategy,
whereas \tool{} contributes a complementary top-down, modular approach to specification synthesis with continuous specification validation.
\specgen{}~\cite{Ma2025} addresses a different problem: generating specifications for existing code,
where the reference code can be used for validation.
In contrast, \tool{} focuses on generating accurate formal specifications from natural language intent.
We believe that our approach can be combined with these proof generation techniques to establish a complete pipeline
from natural language intent to verified code.

\paragraph{Neuro-Symbolic Program Synthesis}
Recent years have seen significant advancements in neuro-symbolic program synthesis that
combine LLMs with symbolic methods to generate programs.
\citet{Ye2021a} uses an RNN model to predict AST nodes from natural language descriptions and uses program analysis to prune unpromising partial programs.
\citet{Li2024e} use LLM outputs to learn probabilistic context-free grammars (PCFGs) and guide
the synthesis process.
\citet{Cai2025b} propose a neuro-symbolic program refinement framework that
transforms high-level formal specifications into executable code.
They combine LLMs with automated theorem provers, where the model generates program refinement rules and the prover
verifies their correctness.
These neuro-symbolic program synthesis techniques are effective for generating programs in domain-specific languages~\cite{Barnaby2024,Chen2021d}.
\tool{} is also based on a neuro-symbolic synthesis framework that combines an LLM with an automated theorem prover.
However, \tool{} focuses on synthesizing formal specifications from natural language intent
while their work focuses on synthesizing executable code from formal specifications.


\paragraph{Structured Reasoning with LLMs}
\tool{} is inspired by recent advances in structured reasoning techniques for LLMs.
Least-to-Most prompting decomposes complex problems into simpler subproblems, solving them sequentially~\cite{Zhou2023a}.
Tree of Thoughts (ToT) explores multiple reasoning paths in a tree structure, allowing language models to deliberate and backtrack when needed~\cite{Yao2023}.
These methods improve model performance by decomposing complex tasks into manageable units and systematically exploring the solution space.
When combined with search algorithms (e.g., MCTS), they effectively solve challenging problems in domains such as mathematics and competitive programming.
We adapt these structured reasoning techniques to extract formal specifications from natural language intent.
To incorporate these ideas into the specification synthesis problem,
we introduce a new concept: \emph{informal definitions}.
Each informal definition provides a natural language description
and a typed signature, but lacks a formal body.
This provides a structured way to define auxiliary definitions using natural language,
which enables both top-down modular synthesis and continuous validation of partial specifications.

%% file: src/conclusion.tex
\section{Conclusion}%
\label{sec:conclusion}

We have presented \tool{}, a neuro-symbolic approach to extracting
formal specifications from natural language descriptions.
The key idea is to perform a top-down and modular specification extraction at the function level
and continuously validate the correctness of intermediate specifications.
This approach breaks down the complex task of specification extraction into smaller and more manageable sub-tasks.
This modular approach significantly reduces the reasoning burden on LLMs,
enabling them to generate more accurate and reliable specifications.
We evaluated \tool{} on a wide range of benchmarks
and demonstrated its effectiveness in generating formal specifications from natural language descriptions.
The results show that \tool{} consistently outperforms existing methods,
highlighting the benefits of our approach.

%% file: src/data-availability.tex
\section*{Data-Availability Statement}

\tool{} is available on GitHub (\url{https://github.com/prosyslab/expecto-artifact}) and Zenodo (\url{https://doi.org/10.5281/zenodo.19450217})~\cite{Lee2026}.
These resources include detailed instructions and scripts needed to reproduce the experiments described in this paper.
They also contain the preprocessed datasets used for those experiments.

%% file: src/ack.tex
\section*{Acknowledgements}
This work was partly supported by the National Research Foundation of Korea (NRF) grant funded by the Korea government (MSIT) (No. RS-2024-00338454, RS-2021-NR060080).
This work was partly supported by the Institute of Information \& Communications Technology Planning \& Evaluation (IITP) grant funded by
the Korea government (MSIT) (No. RS-2025-02305705, Development of AI agents to improve the accessibility of mobile app services for the elderly).